\documentclass[reprint,a4paper,twocolumn,aps,prb,nopacs,superscriptaddress,longbibliography]{revtex4-2}
\usepackage{mhchem}
\usepackage{fancyhdr}
\usepackage{bigdelim}
\usepackage{float}
\usepackage[english]{babel}
\usepackage[utf8]{inputenc}
\usepackage{fancyhdr}
\usepackage{sidecap}
\usepackage{multirow}

\usepackage{graphicx}
\usepackage{tabularx}
\usepackage{braket}
\usepackage{tikz}
\usepackage{color}
\usepackage{amsmath}
\usepackage[colorlinks=True, linkcolor=blue, filecolor=magenta, urlcolor=blue,citecolor=blue]{hyperref}
\usepackage[nameinlink,capitalise]{cleveref}

\begin{document}
\title{{Enhancement of anomalous Hall effect in electron-doped kagome antiferromagnet  Mn$_{3}$Sn}}

\author{Shubhankar Paul}
\email{shubhp@iitk.ac.in}
\author{Dipak Sahu}
\author{Bharti}
\author{Jayanta Mandal}
\author{Chanchal Sow}
\email{chanchal@iitk.ac.in}
\affiliation{Department of Physics, Indian Institute of Technology Kanpur, Kanpur 208016, India}
	
\date{\today}
\begin{abstract}

The interplay between topology and magnetism in Mn$_3$Sn leads to a complex magnetic phase diagram and emergent Hall responses, including the anomalous Hall effect (AHE) and topological Hall effect.
Electron doping at the Mn site effectively perturbs the kagome lattice symmetry in Mn$_3$Sn. Here, we utilize this effect to tailor AHE in Mn$_{3-x}$Co$_x$Sn single crystals.
Pristine Mn$_3$Sn crystals exhibit anomalous Hall resistivity and additional Hall resistivity of about 2.35 and 1.95 $\mu\Omega$ cm, respectively, at 290 K. 
Upon Co doping, an additional weak-ferromagnetic phase ($T_\mathrm{S1}\approx 210$ K) arises due to the canting of magnetic moments away from the kagome plane (toward $c$-axis).
Most importantly, with minute Co doping (8\%), anamolous Hall resistivity ($\rho^\mathrm{A}_{zx}$) is enhanced by 4 times near {$T_\mathrm{S1}$}.
Such enhancement in AHE is attributed to enhancement of Dzyaloshinskii–Moriya interaction and octupolar ordering within the kagome plane, owing to local structural distortion through compressive strain upon Co doping.
Our results encourage the exploration of other magnetic dopants and study magnetic-texture–driven transport phenomena in kagome antiferromagnets for spintronic applications.

\end{abstract}

\maketitle

\section{Introduction}
The quantum nature of electrons in magnetic topological materials gives rise to a wide range of intriguing electromagnetic phenomena through the interplay among structural, magnetic, and electronic degrees of freedom \cite{tokura2017emergent}.
Among these phenomena, the anomalous Hall effect (AHE) has attracted significant interest owing to its potential for enabling energy-efficient electronic and spintronic devices \cite{fujishiro2021giant,vsmejkal2018topological,wang2022noncollinear}.
Unlike the ordinary Hall effect (OHE), the AHE arises from broken time-reversal symmetry associated with magnetic ordering and spin–orbit coupling (SOC), producing a transverse voltage that scales with magnetization \cite{zeng2006linear}.
In conventional ferromagnets (FMs), the AHE originates from both extrinsic scattering mechanisms \cite{smit1955spontaneous,smit1958spontaneous} and intrinsic Berry-curvature effect associated with SOC \cite{RevModPhys.82.1539, RevModPhys.82.1959}.
In contrast, antiferromagnets (AFMs) do not show AHE due to their vanishing net magnetization.
However, time-reversal-symmetry-broken AFMs (such as altermagnets, noncollinear chiral AFMs etc.) can host a sizable AHE through symmetry-protected Berry curvature in momentum space \cite{PhysRevLett.112.017205,vsmejkal2022emerging}.
The intrinsic anomalous Hall conductivity arises from the Berry curvature, theoretically expressed as \cite{RevModPhys.82.1539,RevModPhys.82.1959}:
\begin{equation}
\sigma_{ij}^\mathrm{A}
=
-\frac{e^{2}}{\hbar}
\sum_{n}
\int_{\mathrm{BZ}}
\frac{d^{3}\boldsymbol{k}}{(2\pi)^{3}}
\,f_{n}(\boldsymbol{k})\,\Omega^{k}_{n}(\boldsymbol{k}).
\end{equation}
Here, $\Omega^{k}_{n}(\boldsymbol{k})$ is the out-of-plane (OP) component of the Berry curvature associated with band index n, and $f_{n}(\boldsymbol{k})$ is the Fermi–Dirac distribution function.
The indices $i$, $j$, and $k$ represent the three orthogonal crystallographic directions $x$, $y$, and $z$.
A prominent example among noncollinear chiral AFMs is Mn$_3$X (X = Sn, Ge), where large AHE have been observed despite the absence of significant magnetization \cite{nakatsuji2015large,kubler2014non,nayak2016large,PhysRevLett.119.056601,ikhlas2017large,chen2021anomalous}.
A breakthrough in AFM spintronics was achieved with the discovery of pronounced AHE at room temperature in Mn$_3$Sn \cite{nakatsuji2015large}.
   
\begin{figure*}
		\begin{center}
			\includegraphics[scale=0.62]{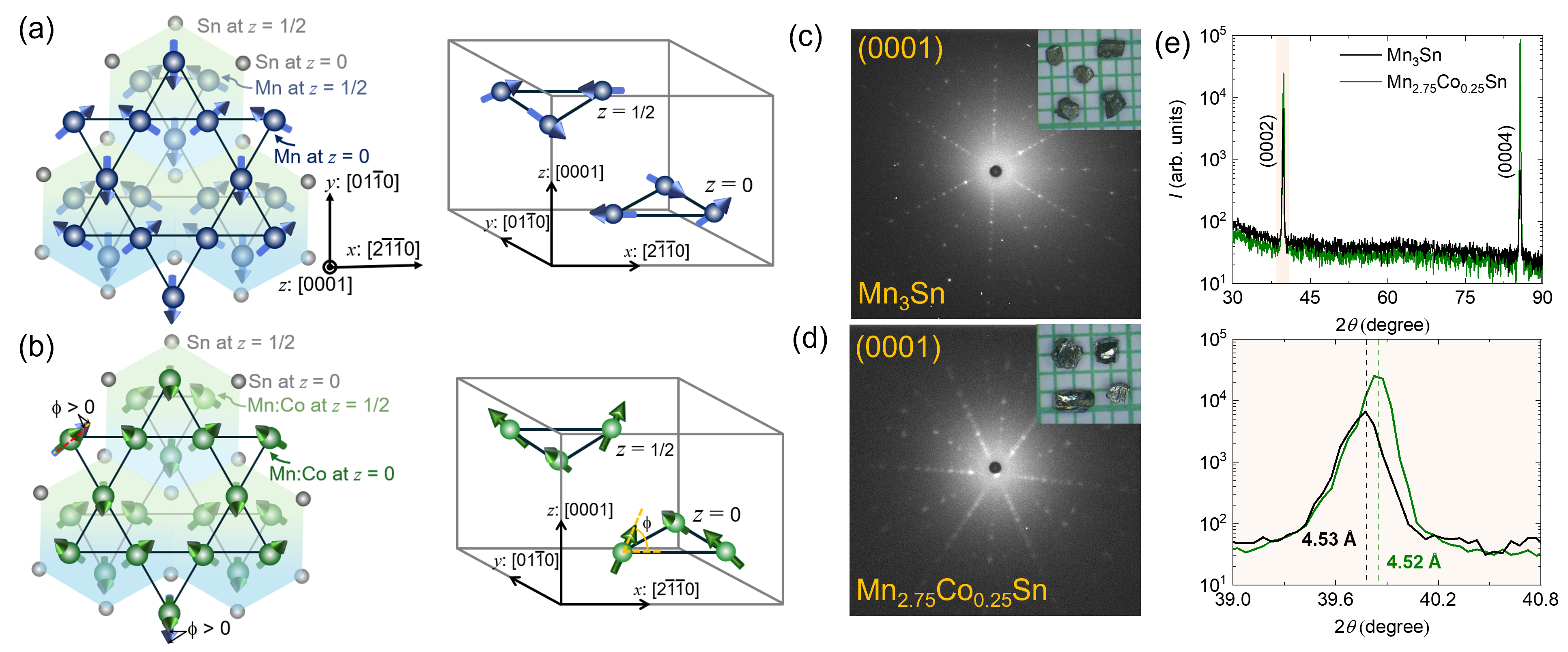}
			\caption{Schematic illustration of crystal structures: (a) Mn$_3$Sn and (b) Mn$_{2.75}$Co$_{0.25}$Sn. Mn atoms form kagome layers with NTS arrangement. The dark and light color spheres represent atoms located in the kagome planes at $z~=~0$ and $z~=~1/2$, respectively. The magnetic moments on an octahedron composed of two neighboring triangular units from adjacent kagome layers give rise to a cluster magnetic octupole moment. Co doping induces spin canting of the magnetic moments toward the $c$-axis by an angle $\phi$. A recent neutron diffraction work suggests that the value of $\phi \approx 10^{0}$ at 300 K \cite{fan2026room}. (c)-(d) Laue diffraction patterns of both grown crystals taken perpendicular to the (0001) direction. The insets show an optical image of the grown single crystals. (e) X-ray patterns recorded from the (00\emph{l}) planes of both crystals. The bottom panel shows a zoomed-in view of the x-ray pattern, which clearly shows a difference in the OP lattice parameters between them.}
			\label{fig1}
		\end{center}
	\end{figure*}

Mn$_3$Sn is a hexagonal chiral AFM with breathing kagome networks of Mn atoms in the $ab$-plane \cite{tomiyoshi1982magnetic,nakatsuji2015large}, stacked along the $c$-axis [Fig.~\ref{fig1}(a)].
Below N\'eel temperature ($T_\mathrm{N}\approx412~$K), the interplay of inter-site AFM exchange and Dzyaloshinskii–Moriya interactions (DMI) produce a $120^\circ$ noncollinear triangular spin (NTS) structure with negative vector chirality, corresponding to a ferroic ordering of cluster magnetic octupoles [Fig.~\ref{fig1}(a)] on the kagome bilayers  \cite{higo2018large,ikhlas2017large}.
Such magnetic octupole order in Mn$_3$Sn breaks time-reversal symmetry and hosts Weyl nodes, leading to an AHE as well as other emergent phenomena such as spin Hall effect \cite{kimata2019magnetic,PhysRevLett.119.187204}, anomalous Nernst effect \cite{PhysRevLett.119.056601}, electric field-driven Hall signal switching \cite{tsai2020electrical,higo2022perpendicular}, and Kondo behavior \cite{khadka2020kondo}.
Upon cooling, the room-temperature NTS structure evolves into a noncollinear spin-spiral (NSS) structure with a finite magnetization along the crystallographic $c$-axis \cite{yan2019room,sung2018magnetic,duan2015magnetic}.
Apart from OHE and AHE, THE has also been observed in Mn$_3$Sn, arising from nontrivial spin configurations within magnetic domain walls \cite{yan2019room}.
In addition to this, noncoplanar spin textures with finite scalar spin chirality [SSC; $ \chi_{ijk}~=~\mathbf{S}_i \cdot (\mathbf{S}_j \times \mathbf{S}_k) $], can also induce an additional Hall response due to the real-space Berry phase \cite{PhysRevLett.90.047202}.
Therefore, Mn$_3$Sn offers an effective route for tuning the AHE via external stimuli such as carrier doping \cite{liu2020evolution,low2022tuning,singh2024higher,hanggai2025complex,yano2024tuning,low2024topological}, strain \cite{shukla2024impact,ikhlas2022piezomagnetic}, and pressure \cite{PhysRevResearch.2.043366}.
Substitution of foreign elements at the Mn sites perturbs the kagome lattice symmetry and alters the magnetic anisotropy, leading to large AHE and modified DMI and exchange interactions \cite{liu2020evolution,low2022tuning,singh2024higher,yano2024tuning}.
In this regard, several dopants, including Fe \cite{low2022tuning,liu2020evolution,singh2024higher,yano2024tuning}, Cr \cite{yano2024tuning}, and Si \cite{yano2024tuning}, have been employed to enhance the AHE in Mn$_3$Sn.
However, high concentrations of magnetic dopants destabilize the antiferromagnetic ground state \cite{liu2020evolution,low2022tuning,singh2024higher,yano2024tuning}.
In particular, Fe doping, $x > 0.3$ induces ferromagnetic phase which competes with antiferromagnetic phase and beyond $x = 1.0$ favors ferromagnetic ground state \cite{felez2017magnetic,singh2024higher}.
To elucidate the influence of electron doping at the Mn sites on the magnetotransport properties of Mn$_3$Sn, a small amount of Co ($\sim$8\%) is introduced while preserving the kagome AFM structure.
Co substitution at the Mn sites nominally increases the valence-electron count, as Co has two more valence electrons than Mn. Thus, Mn$_{3-x}$Co$_x$Sn can be regarded as electron-doped, with a nominal addition of $2x$ electrons per formula unit. In particular, Co (3$d^7$) introduces a distinct electron count that balances between collinear and non-collinear exchange pathways \cite{zhang2026giant,fan2026room}.  This stabilizes non-coplanar textures through enhancement of higher-order exchange interactions. Electron doping modifies the magnetic ground state of Mn$_3$Sn through 4- and 6-spin exchange interactions. The Mn-3$d$ states predominantly contribute to the electronic states near the Fermi level. Pronounced electron accumulation among the three Mn sites within each kagome triangle indicates strong in-plane Mn–Mn coupling. Such 3$d$-electron localization promotes the DMI and stabilizes octupolar order within the kagome plane, that could enhance AHE in Mn$_{3-x}$Co$_x$Sn \cite{zhang2026giant,fan2026room}.

In this work, we successfully grew Mn$_{3-x}$Co$_x$Sn ($x=0$ and $0.25$) single crystals and systematically investigated the effects of Co substitution at the Mn sites on their structural, magnetic, and Hall transport properties.
We find that Co doping induces an enhancement in AHE at 210 K while suppressing the additional Hall contribution.

\section{Experimental}
Single crystals of Mn$_{3-x}$Co$_x$Sn ($x = 0, 0.25$) were grown via the self-flux method \cite{paul2026field,paul2026CrSb}.
High-purity Mn (99.99\%), Co (99.999\%), and Sn (99.99\%) were placed in an alumina crucible in the atomic ratio $(7-x):x:3$ and sealed in an evacuated quartz tube (~10$^{-5}$ mbar).
The tube was heated to 1000 $^{\circ}$C at 100 $^{\circ}$C/h, held for 6 h, and then slowly cooled to 900 $^{\circ}$C at 1.25 $^{\circ}$C/h.
The excess flux was removed by centrifugation at 900 $^{\circ}$C.
The hexagonal morphology crystals were formed at the bottom of the crucible.
Phase purity and crystal quality were verified using X-ray diffraction (XRD; Rigaku Miniflex 600-C), Laue backscattering (Rigaku RASCO-BLII), and energy-dispersive X-ray spectroscopy (EDX) (W-SEM system; JSM-6010LA; JEOL).
Magnetization measurements were performed using a SQUID magnetometer (Quantum Design MPMS-XL), while electrical resistivity was measured with a custom-made transport setup \cite{paul2025growth,paul2025nonanalytic,paul2026CrSb,wu2025fermi,osumi2025ARPES}.
A six-probe configuration was employed to simultaneously measure the longitudinal resistivity ($\rho_{zz}$) and Hall resistivity ($\rho_{zx}$). Electrical contacts were made using silver epoxy (EPO-TEK, H20E) and 25~$\mu$m gold wires were attached to the sample surface \cite{paul2025growth,paul2026multi}. A DC current of 10 mA was applied in delta mode using a Keithley current source (Model 6221), and the voltage was measured with a nanovoltmeter (Model 2182A).
To eliminate the contribution of longitudinal resistivity arising from possible probe misalignment, the field-dependent longitudinal resistivity ($\rho_{zz}$) and Hall resistivity ($\rho_{zx}$) data were symmetrized and antisymmetrized, respectively, using
$\rho_{zz}=\frac{\rho_{zz}(\mu_0H)\ +\ \rho_{zz}(-\mu_0H)}{2}$
and $\rho_{zx}=\frac{\rho_{zx}(\mu_0H)\ -\ \rho_{zx}(-\mu_0H)}{2}$.

\begin{figure*}
		\begin{center}
			\includegraphics[scale=0.68]{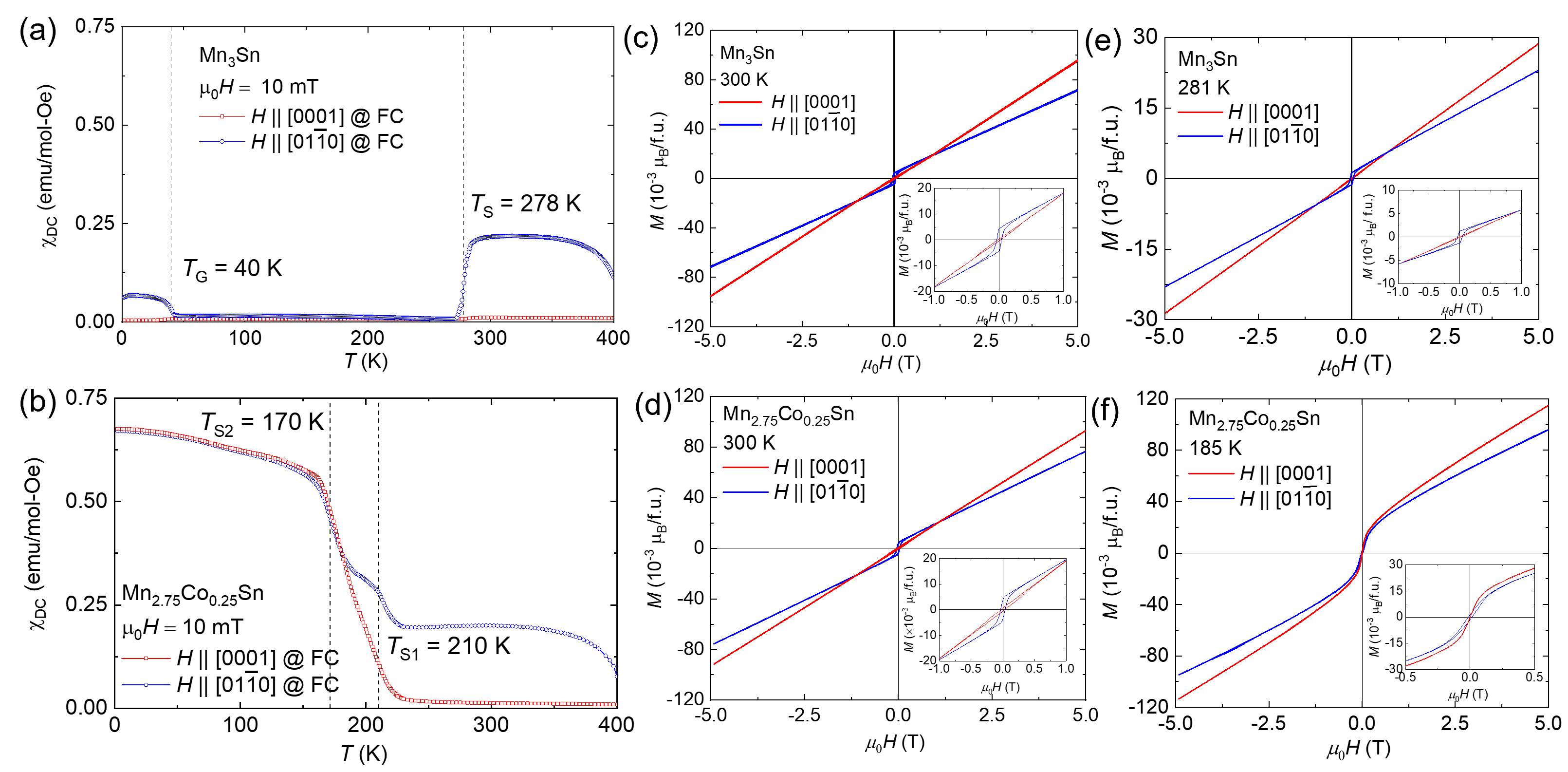}
			\caption{Temperature-dependent magnetic susceptibility of (a) Mn$_3$Sn and (b) Mn$_{2.75}$Co$_{0.25}$Sn single crystals measured at 10 mT field along the [0001] and $[01\bar{1}0]$ directions in the field-cooled condition. (c)-(d) Magnetic hysteresis curve of Mn$_3$Sn and Mn$_{2.75}$Co$_{0.25}$Sn measured with the magnetic field applied along $H \parallel [01\bar{1}0]$ and $H \parallel [0001]$ at 300~K and (e)–(f) measured at the SRT temperature. The insets show enlarged views of the respective $M-H$ curves, highlighting the low-field magnetic response.}
			\label{fig2}
		\end{center}
	\end{figure*}


\section{ RESULTS AND DISCUSSION}
\subsection{Structural characterization}
Single crystals of Mn$_{3-x}$Co$_x$Sn ($x = 0$ and 0.25) with a hexagonal P6$_3$/mmc structure were grown with typical sizes of about $1\times1\times2$ mm$^{3}$ as shown in the inset of Fig.~\ref{fig1}(c) and~\ref{fig1}(d).
The crystallographic directions are identified by Laue diffraction patterns, as shown in Figs.~\ref{fig1}(c) and~\ref{fig1}(d).
The EDX analysis further confirmed the sample stoichiometries as Mn$_{3.03}$Sn$_{0.97}$ and Mn$_{2.74}$Co$_{0.26}$Sn.
Figure~\ref{fig1}(e) shows the XRD pattern of both single crystals measured at room temperature.
The diffraction patterns reveal pronounced (00\emph{l}) reflections, indicating superior crystal quality with the crystallographic $c$-axis perpendicular to the $ab$ plane.
In the hexagonal unit cell, Mn and Co atoms occupy the $6h$ Wyckoff positions, while Sn atoms reside at the $2d$ sites \cite{fan2026room,hanggai2025complex}.
The Co doping at the Mn sites is expected to significantly reduce the lattice parameters due to the smaller atomic radius of Co compared to Mn.
Upon Co doping, the lattice contracts by 0.17\% and 0.22\% along $a$ and $c$-axis [see supplementary Fig.~\textcolor{blue}{S1}].
Such lattice contraction is often linked to doping-induced modifications of the crystal lattice, which can stabilize the NTS at low temperature.
The contributions of lattice distortion and disorder may be assessed through detailed magnetic and magneto-transport properties.

\subsection{Magnetization}
The effect of Co doping on the magnetic properties of Mn$_3$Sn is investigated using temperature-dependent dc susceptibility ($\chi_\mathrm{DC}= M/H$), with $H\parallel [0001]$ (out-of plane) and $H\parallel[01\bar{1}0]$ (in-plane) over the temperature range 2-400 K, as shown in Figs.~\ref{fig2}(a) and \ref{fig2}(b).
The transition temperatures are evaluated from the extrema of $d\chi/dT$.
Upon heating, Mn$_3$Sn undergoes three magnetic phase transitions: a spin-glass (SG) transition at $T_\mathrm{G}$~=~40 K \cite{feng2006glassy}, a transition from NSS to NTS structure with finite magnetization at $T_\mathrm{S}=278$~K, and a Néel transition at $T_\mathrm{N} \sim412$~K \cite{paul2026field} from an antiferromagnetically ordered triangular state to the paramagnetic phase [Fig.~\ref{fig2}(a)], consistent with previous reports \cite{nakatsuji2015large,yan2019room}.
On the other hand, Co doping induces a weak ferromagnetic (WFM) transition near $T_\mathrm{S1}=210$~K [Fig.~\ref{fig2}(b)], which likely arises from spin canting \cite{singh2024higher,low2022tuning,hanggai2025complex,liu2020evolution,paul2026field}. Upon cooling, the increase in magnetization below $T_\mathrm{S1}$ suggests a WFM-like transition followed by a spin reorientation transition (SRT) at ${T_\mathrm{S2}}$~=~170~K.
Above $T_\mathrm{S}$, Mn$_3$Sn exhibits stronger in-plane (IP) magnetization than the OP component due to distortion-induced weak ferromagnetism of the NTS structure.
Below $T_\mathrm{S}$, there is no significant change in the IP and OP magnetization.
Interestingly, in Mn$_{2.75}$Co$_{0.25}$Sn, the OP magnetization remains weak above ${T_\mathrm{S2}}$ but progressively increases on cooling, reflecting the contribution of WFM moments that enhance the net OP magnetic response.
Effect of Co-doping ($x=0.25$) also reduces $T_\mathrm{N}$ by 5 K owing to the introduction of compressive strain (0.17\% and 0.22\% along $a$ and $c$ axes, respectively) in the system. A recent report by Zhang et.al.\cite{zhang2026giant} also finds that compressive strain reduces $T_\mathrm{N}$ drastically. More importantly, such doping-induced strain (local lattice distortion) modifies the out-of-plane DMI and other exchanges \cite{zhang2026giant,fan2026room}. In addition, Co-doping also suppresses the SG behavior attributed to a reduction of inter-site mixing \cite{zhang2026giant}. The absence of SG state is confirmed through a careful analysis of the specific heat measurement [see supplementary Figs.~\textcolor{blue}{S1(b-c)}].

Figures \ref{fig2}(c) and \ref{fig2}(d) show the field-dependent magnetisation [$M(H)$] of Mn$_3$Sn and Mn$_{2.75}$Co$_{0.25}$Sn single crystal, respectively, measured at room temperature with the magnetic field applied along the [0001] and [01$\bar{1}$0] directions.
At 300 K, the magnetization of both crystals exhibits a linear (non-saturating) field dependence at high field, characteristic of a typical AFM.
The IP magnetization shows a WFM-like behavior
at low fields, accompanied by a hysteresis loop with a coercive field of 37~mT [inset of Fig.~\ref{fig2}(c)], arising from kagome lattice distortions \cite{nakatsuji2015large,sung2018magnetic}.
Co doping suppresses IP remanent magnetization at 300 K from $4.4\times10^{-3}$ to $3.6\times10^{-3}\mu_\mathrm{B}/\mathrm{f.u.}$ for Mn$_3$Sn and Mn$_{2.75}$Co$_{0.25}$Sn, respectively, corresponding to an 18\% reduction. In contrast, OP remanent magnetization increases substantially from $0.37\times10^{-3}$ to $0.68\times10^{-3}~\mu_B/\mathrm{f.u.}$, suggesting an 83\% enhancement.
The coercivity, however, remains nearly unchanged upon Co doping [inset of Fig.~\ref{fig2}\textcolor{blue}{(d)}].
Such behavior is likely associated with distortions of the equilateral NTS structure arising from the different atomic sizes of Mn and Co, together with spin canting away from the kagome plane.
Further, $M-H$ measurements were performed at SRT temperature as shown in Figs.~\ref{fig2}(e) and \ref{fig2}(f).
For Mn$_3$Sn, the IP remnant magnetization decreases to $1.28~\times~10^{-3}~\mu_\mathrm{B}/\mathrm{f.u.}$, about 70\% compared to its room-temperature value, while the coercivity remains constant.
In contrast, for Mn$_{2.75}$Co$_{0.25}$Sn, the OP $M-H$ hysteresis loop exhibits a sigmoidal nature with nearly zero hysteresis, whereas the IP coercivity is reduced (by $\sim$60\%) from 38.5~mT (300 K) to 14~mT (185 K) as shown in Fig.~\ref{fig2}(f).
The larger OP magnetization compared to the IP component indicates a canting of the magnetic moments from the $ab$ plane toward the $c$ direction \cite{hanggai2025complex,singh2024higher}.

\begin{figure}[b]
		\begin{center}
			\includegraphics[scale=0.48]{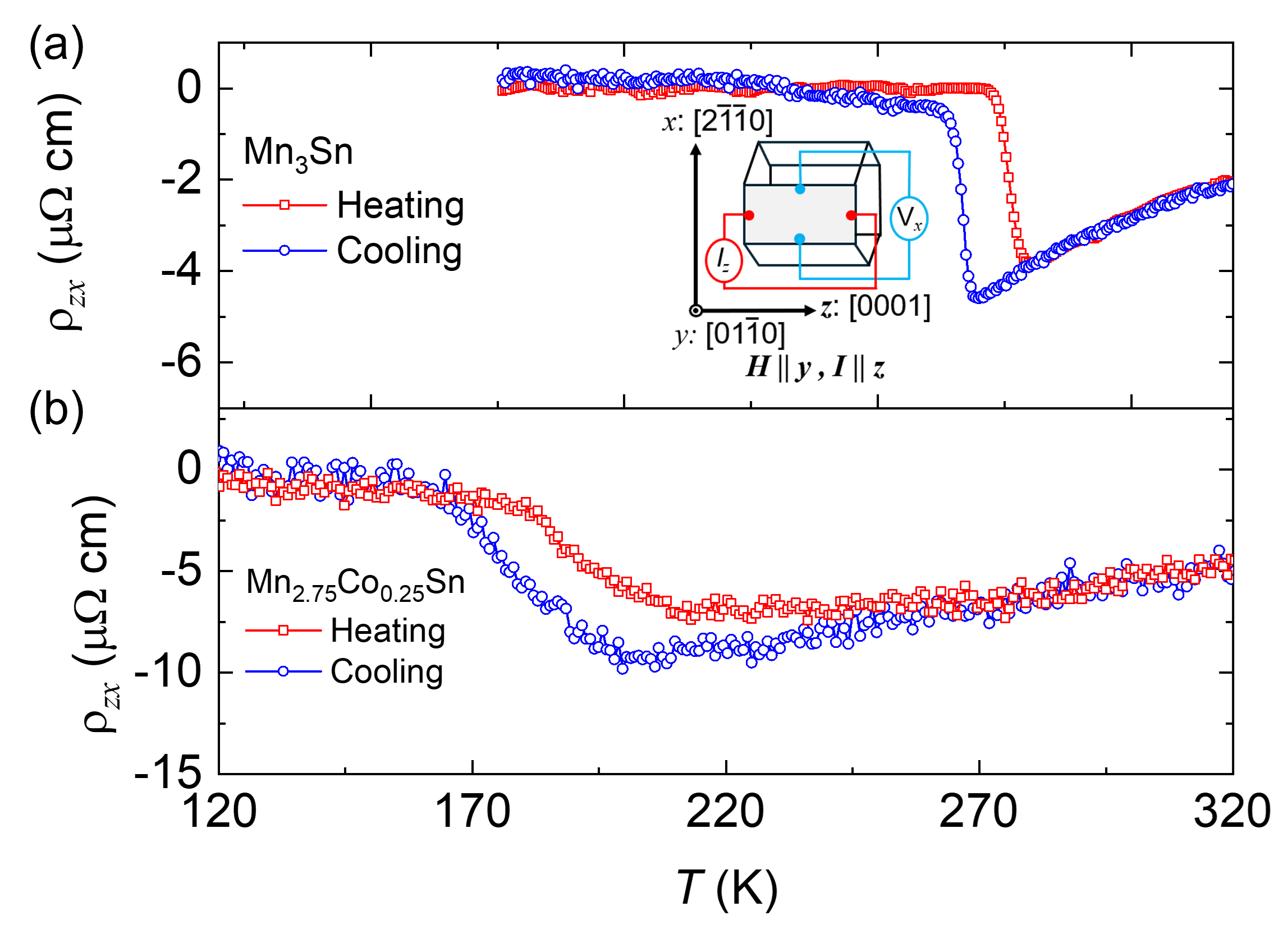}
			\caption{Temperature-dependent $\rho_{zx}(T)$ of (a) Mn$_3$Sn and (b) Mn$_{2.75}$Co$_{0.25}$Sn single crystals measured during heating and cooling cycle at $\mu_0H=0.2~T$ along $H~||~[01\bar{1}0]$ and $I~||~[0001]$. The inset in (a) shows the magnetotransport measurement geometry for both crystals.}
			\label{fig3}
		\end{center}
	\end{figure}
\begin{figure*}[t]
		\begin{center}
			\includegraphics[scale=0.55]{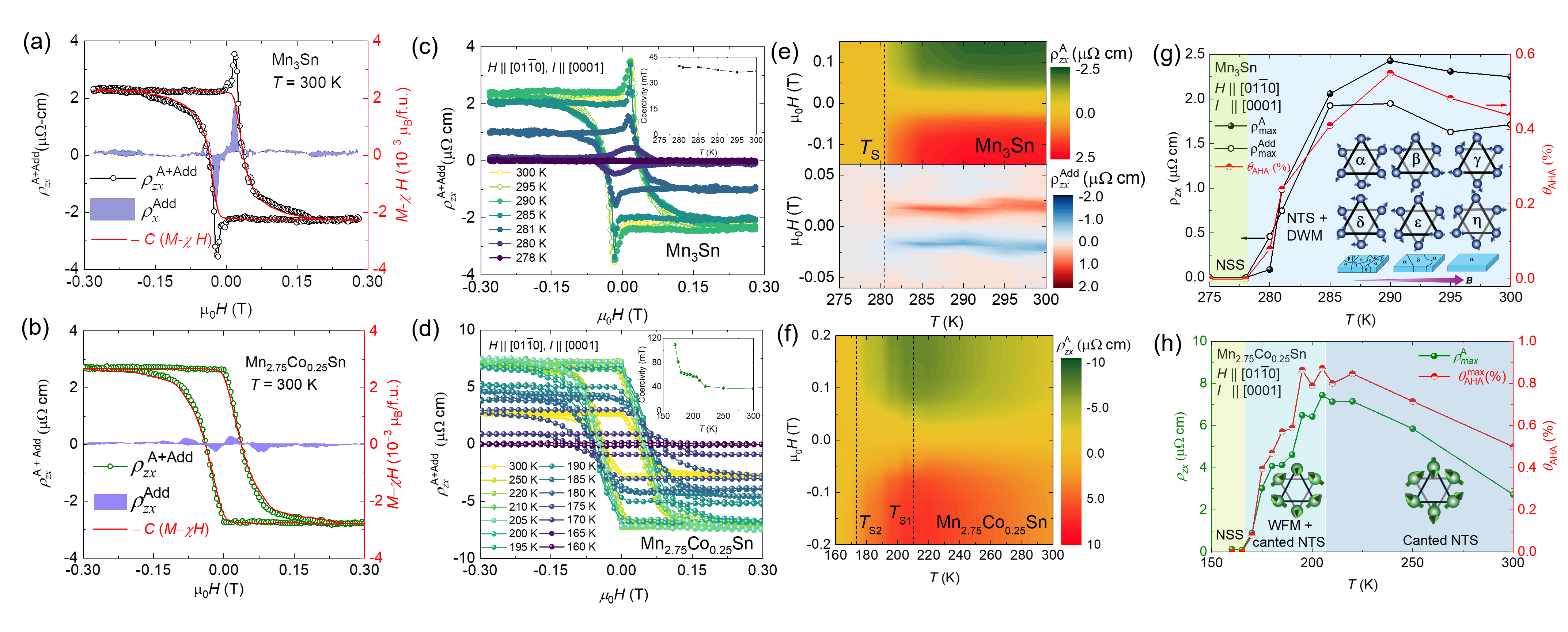}
			\caption{Field-dependent Hall resistivity ($\rho^\mathrm{A+{Add}}_{zx}$) at 300 K with the magnetic field applied along [01$\bar{1}$0] direction for (a) Mn$_3$Sn and Mn$_{2.75}$Co$_{0.25}$Sn. Note that $\rho^\mathrm{N}(H)$ contribution is subtracted from the total $\rho_{zx}$. The magnetization with the high-field linear component is subtracted and shown on the right axis. The $\rho^\mathrm{Add}_{zx}$, is estimated by comparing the $\rho_{zx}(H)$ and $M(H)$ hysteresis loops using $\rho_{zx}^{\mathrm{Add}}(H)=-\rho_{zx}^\mathrm{A}(H)-R_\mathrm{s}(M-\chi H)$. (c)-(d) Field-dependent $\rho^\mathrm{A+Add}_{zx}$ at various temperatures for both crystals. Insets show the coercivity of $\rho_{zx}$ at different temperatures. (e)-(f) 2D colour maps of $\rho^\mathrm{A}_{zx}$ and $\rho^\mathrm{{Add}}_{zx}$ as a function of temperature and magnetic field for both crystals. (g)-(h) Temperature-dependent maximum of $\rho^\mathrm{A}_\mathrm{max}$ and $\rho^\mathrm{{Add}}_\mathrm{max}$ plotted in the left axis. The absolute anomalous Hall angle, $\theta_{\mathrm{AHA}} = \rho_{zx}^\mathrm{A}/\rho_{zz}$, as a function of temperature is shown on the right axis. Insets of (g) schematically illustrate the evolution of magnetic domains with field. The insets of (h) depict the possible magnetic spin configurations associated with the canted NTS and WFM+canted NTS phases.}
			\label{fig4}
		\end{center}
	\end{figure*}
\subsection{Hall resistivity}
Figures~\ref{fig3}(a) and \ref{fig3}(b) show the temperature dependence of the Hall resistivity ($\rho_{zx}$) measured with the magnetic field applied along $H \parallel [01\bar{1}0]$ and the electrical current along $I \parallel [0001]$ for Mn$_3$Sn and Mn$_{2.75}$Co$_{0.25}$Sn, respectively.
Longitudinal resistivity contribution [see supplementary Fig.~\textcolor{blue}{S1(d)} and \textcolor{blue}{S1(e)}] subtracted from the total measured resistivity to eliminate the longitudinal signal and extract the Hall resistivity. 
Mn$_3$Sn exhibits a nearly linear increase in $\rho_{zx}$ (negatively) with decreasing temperature down to 270~K, followed by a sharp jump at 269~K. Upon further cooling, the Hall resistivity gradually diminishes and approaches zero. A pronounced thermal hysteresis is observed between the heating and cooling cycles, with a hysteresis width of 15 K.
Such pronounced $\rho_{zx}$ is primarily induced by the nonzero Berry curvature in momentum space \cite{sung2018magnetic,yan2019room}. However, below 270 K, spin reorientation (NTS to NSS) suppresses the Berry curvature contribution, resulting in a negligible $\rho_{zx}$.
In case of, Mn$_{2.75}$Co$_{0.25}$Sn shows a relatively weaker linear increase (negatively) in $\rho_{zx}$ down to 190~K, followed by a broad jump at 185~K.
Then $\rho_{zx}$ decreases to zero at 170 K, with a broad hysteresis of width 75 K.
It is important to notice that the $\rho_{zx}$ increases significantly (1.8 times) from 5 $\mu\Omega$~cm (Mn$_3$Sn) to nearly 9 $\mu\Omega$~cm (Mn$_{2.75}$Co$_{0.25}$Sn).

The field-dependent Hall resistivity of ferromagnetic metal is commonly described by \cite{PhysRev.95.1154},
\begin{equation}
\rho_\mathrm{H} (H )= \rho^\mathrm{N}(H)+\rho^\mathrm{A}(H)=R_0\mu_0H+R_\mathrm{s}\mu_0M.
\end{equation}
Here, the terms $R_0\mu_0H$ and $R_\mathrm{s}\mu_0M$ correspond to the ordinary Hall contribution and the magnetization-induced anomalous Hall contribution, respectively.
Where $R_0$ and $R_\mathrm{s}$ denote the ordinary and anomalous Hall coefficients, respectively, while  $\mu_0$ is the free-space permeability.
The coefficients, $R_0$ and $R_\mathrm{s}$, are determined from the slope of the linear fit to the high-field region of the Hall resistivity as a function of magnetic field and magnetization, respectively.
Figures~\ref{fig4}(a) and \ref{fig4}(b) show the field-dependent Hall resistivity at 300~K with the magnetic field applied along the [01$\bar{1}$0] direction for Mn$_3$Sn and Mn$_{2.75}$Co$_{0.25}$Sn single crystals, respectively.
Note that in Figs.~\ref{fig4}(a) and \ref{fig4}(b), $\rho_{zx}(H)$ is extracted by subtracting the linear normal Hall component [$\rho^\mathrm{N}(H)~=$ $\mu_0R_0H$] from the measured data.
The value of $R_0$ for Mn$_3$Sn and Mn$_{2.75}$Co$_{0.25}$Sn at 300~K is obtained to be $4.29~\times$~10$^{-3}$ and $4.88~\times$~10$^{-3}$ cm$^3$/C, respectively.
This suggests that $\rho^\mathrm{N}(H)$ is much smaller than the measured Hall resistivity, consistent with the previous report \cite{low2022tuning}.
For Mn$_3$Sn, $\rho_{zx}(H)$ shows a clear hysteresis loop at room temperature with a clear cusp at~17.2~mT, indicating the presence of AHE along with an additional Hall contribution [Fig.~\ref{fig4}(a)].
Thus, the total Hall resistivity can be expressed as \cite{yan2019room,kimbell2022challenges},
\begin{equation}
\rho_\mathrm{H} (H )= R_0\mu_0H+R_\mathrm{s}\mu_0M +\rho^\mathrm{Add}(H).
\end{equation}
By comparing the $\rho_{zx}^\mathrm{A+{Add}}(H)$ and corresponding $M(H)$ curves, the additional Hall resistivity $\rho_{zx}^{\mathrm{Add}}$ was extracted from the hysteresis loops using $\rho_{zx}^{\mathrm{\textcolor{black}{Add}}}(H)=-\rho_{zx}^\mathrm{A}(H)-R_\mathrm{s}(M-\chi H)$, where $\rho_{zx}^\mathrm{A}(H)$ is the anomalous hall resistivity, $\chi$ is the high-field susceptibility \cite{yan2019room}.
We observe a sizable $\rho_{zx}^{\mathrm{A}}$ of about~2.35 $\mu\Omega$~cm at zero magnetic field and $C=~0.59$~cm$^3$/C at 300 K [Fig.~\ref{fig4}(a)], consistent with earlier reports \cite{yan2019room,sung2018magnetic}.
Since $|R_\mathrm{s}| >> |R_0|$, $\rho_{zx} (H)$ is dominated by AHE, while $\rho^\mathrm{N}(H)$ contribution is negligible.
\begin{table*}
    \caption{Comparison of structural, magnetic, and transport properties of Mn$_{3-x}$M$_x$Sn (M = Co, Fe, Cr) single crystals and thin films. Residual resistivity ratio (RRR = $\rho_\mathrm{300~K}/\rho_\mathrm{2~K}$) values are reported only for metallic samples. Since semiconducting samples do not allow a meaningful RRR comparison, they are labeled as “semi”.}
    \label{tb1}
    \centering
    \begin{tabular}{lcccccccllll} 
 	\hline 
    \hline \vspace{0.5 mm}
Chemical &$a$&$c$&RRR&$T_\mathrm{N}$&$T_\mathrm{S1}$ & $T_\mathrm{S2}$&$T_\mathrm{G}$&$\rho^\mathrm{A}_{zx}$ & $\rho^\mathrm{Add}_{xy}$  & Crystal size \\ \vspace{0.5 mm}
Composition &$(\AA)$&$(\AA)$&($\rho_\mathrm{300~K}/\rho_\mathrm{2~K}$)&(K)&(K) &(K)& (K)& ($\mu\Omega$~cm) & ($\mu\Omega$~cm) & (mm$^3$) \\
        \hline
Mn$_{3}$Sn~\cite{yan2019room} &5.67&4.52&10&412&-&270&40& 2 (300~K) & 1.7 & 1.5$\times$ 1.5 $\times$3\\
Mn$_{3.02}$Sn$_{0.98}$~\cite{higo2018anomalous}&5.67 & 4.52&2.3&-& -&260&- & 1.5 (300~K) &-  & 40~nm (thin film) \\
Mn$_{3.03}$Sn$_{0.97}$ (\textbf{This work}) &5.67&4.53&11&412&-&278&40& 2.43 (290~K) & 1.41 (300 K) & 1$\times$ 1 $\times$0.5$\sim$2\\
\hline
Mn$_{2.75}$Fe$_{0.25}$Sn~\cite{low2022tuning} &5.67&5.53&1.1& -& 245 & 115 &40 & 3.6 (2~K) & 5 (2 K) & 1.5$\times$ 1 $\times$1\\
Mn$_{2.5}$Fe$_{0.5}$Sn~\cite{singh2024higher} &5.60 & 4.49&semi&320&-&170&-& 5 (5~K) & - & -\\
Mn$_{2.89}$Cr$_{0.11}$Sn~\cite{yano2024tuning}&-&4.527 &1.37&-&-&-&-& 4 (300~K) &-& 1.5$\times$ 1 $\times$3 \\
Mn$_{2.42}$Co$_{0.42}$Sn~\cite{zhang2026giant}&5.60 & 4.48 &semi& 377 &-&-&-& 6 (2~K) & 1.64 (2 K) & 1.5$\times$ 0.5 $\times$7 &\\
Mn$_{2.75}$Co$_{0.25}$Sn (\textbf{This work}) &5.66&4.52&1.8&407 &210 &170&-&9 (210~K) & 2.1 (300 K) & 1$\times$ 0.5$\sim$1 $\times$2\\
    \hline
    \hline
    \end{tabular}
\end{table*}
\noindent Such $\rho_{zx}^{\mathrm{A}}$ in Mn$_3$Sn primarily originates from non-vanishing $k$-space Berry curvature generated near the Weyl nodes by NTS configuration \cite{yan2019room,nakatsuji2015large}.
The value of $\rho_{zx}^{\mathrm{Add}}$ at 300 K reaches $1.7~\mu\Omega$~cm [Fig.~\ref{fig4}(a)].
Generally, an additional Hall contribution beyond the OHE and AHE is commonly interpreted as a THE is often associated with skyrmions \cite{PhysRevLett.93.096806,PhysRevLett.102.186601,PhysRevLett.102.186602,doi:10.1126/science.aau0968} and non-coplanar spin-structured systems \cite{roychowdhury2021giant,PhysRevMaterials.5.034405,doi:10.1126/sciadv.abe2680}.
For stabilizing skyrmion lattices and non-coplanar spin textures in solids, there are four mechanisms have been proposed so far: (i) DMI in non-centrosymmetric systems \cite{park2018magnetic,PhysRevB.91.041122,PhysRevLett.119.087202}, (ii) magnetocrystalline anisotropy in centrosymmetric systems \cite{yu2014biskyrmion,preissinger2021vital}, (iii) chiral domain-wall driven systems \cite{nagase2021observation}, and (iv) systems with field-driven DWs evolution and magnetic anisotropy \cite{yan2019room,low2024topological}.
In Mn$_3$Sn, such an additional Hall contribution is highly anisotropic and may originate from the non-coplanar spin structure induced by magnetic-field-driven evolution of domain walls and magnetocrystalline anisotropy \cite{low2024topological}.
With 8\% Co doping, Mn$_3$Sn does not show any visible cusp [Fig.~\ref{fig4}(b)] although it exhibits a pronounced hysteresis loop with a coercivity of 37~mT, indicating the presence of AHE and suppression of additional Hall contribution.
The estimated value of {$R_\mathrm{s}~=~0.55~\mathrm{cm^3/C}$ at 300 K.
After subtracting $\rho_{{zx}}^{\mathrm{N}}$ and $\rho_{{zx}}^{\mathrm{A}}$, the residual Hall signal was negligible, indicating a minute additional contribution.
The Co doping leads to a small enhancement (nearly 1.1 times) of AHE, resulting in an estimated zero-field $\rho_{\mathrm{zx}}^{\mathrm{A}}$ of approximately \textcolor{blue}{2.7}$~\mu\Omega~\mathrm{cm}$ at 300 K [Fig.~\ref{fig4}(b)].
Figure~\ref{fig4}(c) and \ref{fig4}(d) shows the magnetic field dependence of $\rho_{zx}$ at various temperature for Mn$_3$Sn and Mn$_{2.75}$Co$_{0.25}$Sn, respectively.
For Mn$_3$Sn, a sharp cusp-like feature as well as the magnitude of $\rho_{zx}$ gradually decrease with decreasing temperature and vanish below 280 K, where Mn$_3$Sn enters into NSS phase, and the Hall resistivity exhibits a linear field dependence characteristic of the OHE.
Such a sharp peak in $\rho^\mathrm{Add}_{zx}$ likely originates from a non-coplanar spin component, evolving smoothly with magnetic field and temperature \cite{yan2019room,low2024topological}.
Note that the coercivity of $\rho_{zx}(H)$ remains nearly constant at $\sim 37$~mT over the entire temperature range above $T_\mathrm{S}$, as shown in the inset of Fig.~\ref{fig4}(c) \cite{nakatsuji2015large, yan2019room}.
In case of Mn$_{2.75}$Co$_{0.25}$Sn, the AHE appears above $T_\mathrm{S2}$ and increases with increasing temperature, reaching a maximum near $T_\mathrm{S1}$, followed by a gradual decrease up to room temperature.
The $\rho_{{zx}}^{\mathrm{Add}}$ is nearly absent throughout the entire temperature range.
The enhanced AHE upon Co doping is likely associated with Jahn–Teller-related local structural distortions that can strengthen the out-of-plane DMI and promote the octupolar ordering within the kagome plane 
\cite{zhang2026giant,low2022tuning,fan2026room}.
However, below $T_\mathrm{S2}$ AHE is completely absent, which is attributed to the transition from the NTS to NSS structure while preserving the kagome antiferromagnetic structure upon Co doping.
In contrast, Mn$_{3-x}$Fe$_x$Sn exhibits AHE below $T_\mathrm{S2}$, likely due to competing magnetic phases \cite{singh2024higher,liu2020evolution,low2022tuning,hanggai2025complex}.
Interestingly, the coercive field of $\rho_{zx}$ at 300~K is $\sim 37$~mT and further increases to about 100~mT near $T_\mathrm{S2}$, as shown in the inset of Fig.~\ref{fig4}(d).
At low temperatures, Mn$_{2.75}$Fe$_{0.25}$Sn shows an asymmetric hysteresis in $\rho_{zx}$ \cite{low2022tuning}, whereas no such asymmetry is noticed in Mn$_{2.75}$Co$_{0.25}$Sn crystals.

Figures~\ref{fig4}(e) and \ref{fig4}(f) display the 2D color map of  $\rho^\mathrm{A}_{zx}$ and {$\rho^\mathrm{Add}_{zx}$} in the $H_{[01\bar{1}0]}-T$ plane for Mn$_3$Sn and Mn$_{2.75}$Co$_{0.25}$Sn crystals, respectively.
The green and red colors denote the $\rho^\mathrm{A}_\mathrm{max}$ values obtained during the positive and negative field sweep cycles, respectively.
For Mn$_3$Sn, $\rho^\mathrm{Add}_{zx}$ begins to emerge at 280 K [bottom panel of Fig.~\ref{fig4}(e)], while a pronounced $\rho^\mathrm{A}_{zx}$ becomes clearly visible at 281 K [top panel of Fig.~\ref{fig4}(e)].
Achintya Low $et~al.$ \cite{low2024topological} observed substantial $\rho_{\mathrm{}}^{\mathrm{Add}}$ in the $xy$-plane and $\rho_{{zx}}^{\mathrm{A}}$ in the $zx$-plane in a 6.6\% Mn-deficient crystal, attributed to a noncoplanar spin structure stabilized by magnetocrystalline anisotropy.
Other studies on Mn-rich Mn$_3$Sn systems ($\mathrm{Mn}_{3+\delta}\mathrm{Sn}$) \cite{yan2019room,10.21468/SciPostPhys.5.6.063,li2019chiral} find $\rho_{\mathrm{}}^{\mathrm{Add}}$, attributed to the non-coplanar spin component, evolving smoothly with magnetic field and temperature.
In the present work, the grown Mn$_3$Sn crystals possess 1\% Mn excess and exhibit the coexistence of $\rho_{{zx}}^{\mathrm{A}}$ and $\rho_{{zx}}^{\mathrm{Add}}$ in the $zx$-plane.
Based on these facts, $\rho_{{zx}}^{\mathrm{Add}}$ in Mn$_{3.03}$Sn$_{0.97}$ in the $zx$ plane can be attributed to a non-coplanar spin component induced by excess Mn and is stabilized by the magnetocrystalline anisotropy.
Since $\rho^\mathrm{Add}_{zx}$ is negligible for Mn$_{2.75}$Co$_{0.25}$Sn at the entire temperature range, we plotted the $H_{[01\bar{1}0]}-T$ phase diagram of the extracted $\rho^\mathrm{A}_{zx}$ contributions as shown in Fig.~\ref{fig4}(f).
The $\rho^\mathrm{A}_{zx}$ emerges at $T_\mathrm{S2}$ due to SRT and reaches the maximum value of about 9 $\mu\Omega$~cm at $T_\mathrm{S1}$.
With further increase in temperature, $\rho^\mathrm{A}_{zx}$ decreases to 2.7~$\mu\Omega$~cm at 300~K.
The maximum estimated value of $R_\mathrm{s}$ is 1.83 cm$^3$/C at 210 K, consistent with earlier reports \cite{zhang2026giant}.
To confirm the reproducibility of the enhancement in AHE, additional measurements were performed on another crystal from the same batch, as shown in Supplementary Figs.~\textcolor{blue}{S2(a-c)}.
Compared to other magnetic dopants, Co doping results in the highest $\rho^\mathrm{A}_{zx}$ as summarized in Table~\ref{tb1}.

Figures \ref{fig4}(g) and \ref{fig4}(h) display and $\rho^\mathrm{A}_\mathrm{max} (T)$ and $\rho^\mathrm{Add}_{zx}~(T)$ for Mn$_3$Sn and Mn$_{2.75}$Co$_{0.25}$Sn crystals, respectively.
Mn$_3$Sn exhibits maximum $\rho^\mathrm{A}_{zx}$ and $\rho^\mathrm{Add}_{zx}$ values of about 2.43 and 1.95 $\mu\Omega$~cm, respectively, at 290 K, decreasing to zero across the SRT due to suppression of Berry curvature.
For Mn$_{2.75}$Co$_{0.25}$Sn, $\rho^\mathrm{A}_{zx}$ emerges $T_\mathrm{S2}$ and becomes strongest near $T_\mathrm{S1}$. With further increase in temperature, $\rho^\mathrm{A}_{zx}$ gradually decreases toward room temperature as shown in Fig.~\ref{fig4}(h).
To evaluate the efficiency of the transverse anomalous Hall current with respect to the longitudinal charge current, the temperature-dependent absolute values of anomalous Hall angle (AHA),~$\theta_\mathrm{{AHA}}~=~\sigma_{zx}^\mathrm{A}/\sigma_{zz}$, is plotted on the right axis (red color) of Fig.~\ref{fig4}(g) and Fig.~\ref{fig4}(h) for both crystals.
Mn$_3$Sn exhibits a relatively small $\theta^\mathrm{max}_\mathrm{{AHA}}$ of about 0.5\%, consistent with previous reports \cite{yan2019room,nakatsuji2015large}.
Upon Co doping, an enhancement in $\theta^\mathrm{max}_\mathrm{{AHA}}$ ({$\sim$0.8\%}) is observed, indicating a much stronger intrinsic anomalous Hall conductivity relative to longitudinal dissipation.
It is important to note that the AHE along $xy$ plane ($\rho^\mathrm{A}_{xy}$) is completely absent at 300 K for parent and Mn$_{2.75}$Co$_{0.25}$Sn while $\rho^\mathrm{Add}_{xy}$ contribution is prominent [see supplementary Fig.~ \textcolor{blue}{S2(c)}].

Mn$_{2.75}$Co$_{0.25}$Sn exhibits a NTS arrangement analogous to that of Mn$_3$Sn.
Based on our experimental observations and previous findings, we proposed three distinct magnetic regimes in Mn$_{3-x}$Co$_x$Sn: a canted NTS phase (300–210 K), a coexistence region of WFM and canted NTS phases (210–170 K), and a NSS phase below $T_\mathrm{S2}$, as highlighted in Fig.~\ref{fig4}(h).
These results underscore that a minute Co doping in Mn$_3$Sn provides an effective route for tuning the AHE while preserving the underlying kagome antiferromagnetic structure.

\section{Conclusions}
In summary, we successfully grew Mn$_{3-x}$Co$_x$Sn ($x$ = 0 and 0.25) single crystals and systematically investigated their structural, magnetic, and magnetotransport properties.
Pristine Mn$_3$Sn shows maximum $\rho^\mathrm{A}_{zx}$ and $\rho^\mathrm{Add}_{zx}$ values of 2.35 and 1.95 $\mu\Omega$ cm, respectively, at 290 K in the $zx$-plane, attributed to non-zero $k$-space Berry curvature.
With Co doping (8\%), the $\rho^\mathrm{A}_{zx}$ is enhanced to 9 $\mu\Omega$ cm at 210 K, whereas the $\rho^\mathrm{{Add}}_{zx}$ is completely suppressed.
Such enhancement in $\rho^\mathrm{A}_{zx}$ is attributed to strain-induced local structural distortions that enhance the out-of-plane DMI and stabilize octupolar ordering within the kagome plane.
Our findings motivate the exploration of other magnetic dopants and study the interplay between magnetic textures, electronic structure, and anisotropic transport in kagome AFMs for spintronic applications.

\subsection*{ ACKNOWLEDGMENTS}
We are grateful to Shingo Yonezawa, Yoshiteru Maeno, Giordano Mattoni, Atsutoshi Ikeda, and Wakeel Ahmad for useful discussions and for helping with the Laue diffraction and magnetic measurements.
C.S. acknowledges research grants from Science and Engineering Research Board (SERB), Government of India (Grants No. CRG-2022-005726, EEQ-2022-000883). S.P. and D.S. acknowledge financial support from the IIT Kanpur Fellowship for Academic and Research Excellence (FARE) (Grant No. FA2609012 and Grant No.FA2509021).

\subsection*{DATA AVAILABILITY}
The data supporting this study are available from the corresponding authors upon reasonable request.
\bibliography{ref}  
\end{document}